\documentclass[11pt]{article}
\usepackage[margin=1in]{geometry}
\usepackage{amsmath,amssymb}
\usepackage{graphicx}
\usepackage{booktabs}
\usepackage{xcolor}
\usepackage{enumitem}
\usepackage[numbers,sort&compress]{natbib}
\usepackage[colorlinks=true,linkcolor=blue,citecolor=blue,urlcolor=blue]{hyperref}
\input{numbers}

\newcommand{\chinu}{\chi^2_\nu}
\newcommand{\thetaE}{\theta_{\rm E}}
\newcommand{\kE}{\kappa_{\rm E}}
\newcommand{\geff}{\gamma_{\rm eff}}
\newcommand{\dphi}{\Delta\phi_{\max}}
\newcommand{\pct}[3]{\res{#1}{#2}{#3pct}\%}
\setlist{itemsep=1pt,topsep=3pt}

\title{LensAudit: Auditing Scientific AI Agents for Confidently Wrong Answers\\[4pt]
\large Good residuals are not correct physics in strong-lens modelling}
\author{Guancheng Chen\thanks{\texttt{guancheng.chen@mail.utoronto.ca}} \and Yeyu Wang\thanks{\texttt{yeyu.wang@mail.utoronto.ca}}\\[4pt]
\small Independent Researchers}
\date{}

\begin{document}
\maketitle

\begin{abstract}
AI agents are beginning to carry out scientific analyses end to end, and they are mostly evaluated by whether their output fits the data.
In an inverse problem with degenerate parameters this is not enough: a fit can be perfect while the quantity of interest is undetermined.
We propose to audit scientific agents on exactly such cases, where the truth is known and the correct answer is provably ``the data cannot tell'', and we build such an audit for strong gravitational lensing.
Automated pipelines and, more recently, LLM-driven agents now model strong lenses end to end, and like human modellers they are judged mainly by whether the model reproduces the image.
Imaging alone, however, cannot determine several quantities that lens models are used for.
The mass-sheet transformation (MST) leaves the image unchanged while rescaling the convergence, the radial density slope and the time delays, and an incomplete mass model can absorb an unmodelled perturber into its other parameters.
A solver that reports these quantities with tight error bars and a perfect $\chinu$ is then \emph{confidently wrong}, and nothing in its residuals shows it.
We present LensAudit, a simulated benchmark of 400 lens systems with exactly known truth, in four tiers (clean control, low signal-to-noise, MST trap, and model mismatch), two instrument settings, and a controlled parameter that sets how close the MST is to exact.
A single scorer re-renders every submission, recomputes $\chinu$ itself, and reports calibration, a confidently-wrong rate, and whether the solver flagged the problem.
A classical elliptical power-law (EPL) pipeline with multi-start optimisation and 3000-step chains is calibrated on the control tier (\pct{vtwo}{T0}{cw} confidently wrong) but confidently wrong on \pct{vtwo}{T2}{cw} of MST-trap systems, with a median $\chinu$ of \res{vtwo}{T2}{chi} and \pct{vtwo}{T2}{covkappa} coverage of the convergence at the Einstein radius.
Refitting hides the trap even where it is clearly detectable: MST and subhalo perturbations that change the image by $\Delta\chi^2\sim10^3$ before refitting leave no excess $\chinu$ after it.
The same pipeline with lax sampling settings is already confidently wrong on \pct{vone}{T0}{cw} of control systems.
An oracle solver given the true model family is confidently wrong on \pct{oracle}{T2}{cw} of T2 and \pct{oracle}{T3}{cw} of T3 systems. On T2 its $\kE$, $\geff$ and $\dphi$ intervals are \res{cmp}{T2}{wratiokappa}--\res{cmp}{T2}{wratiogamma} times wider than the EPL ones, which is a lower bound on what imaging leaves undetermined. On T3 an ordinary model comparison prefers the true family in \res{cmp}{T3}{hiddenbicpct}\% of the confidently-wrong cases that $\chinu$ passes.
Regenerating the data with finer numerics than the fit uses leaves these conclusions unchanged (T2: \res{cmp}{T2}{icvocwpct}\% confidently wrong).
No LLM agent is evaluated in this version of the paper. The failure needs none: it belongs to the fit-based evaluation criterion, which agents inherit.
LensAudit turns ``the fit looks good'' into a measurable failure mode, and provides a protocol for auditing lens-modelling agents before their outputs are used for cosmology or dark-matter inference.
The same design, a provable degeneracy plus simulated truth plus joint scoring of fit quality and calibration, applies to any scientific inverse problem in which agents are deployed.
\end{abstract}

\tableofcontents
\newpage

\section{Introduction}
\label{sec:intro}

Strong gravitational lensing turns the light of a background source into arcs and multiple images whose positions, shapes and fluxes depend on the projected mass of the foreground lens.
Lens models built from these images are used to measure the Hubble constant from time delays \citep{Treu2016,Birrer2020}, to constrain the inner density profiles of galaxies, and to detect dark-matter substructure \citep{Vegetti2009}.
The number of known lenses is about to grow by orders of magnitude: \emph{Euclid}'s first quick data release alone yielded several hundred high-confidence lens candidates \citep{EuclidQ1Lenses}, and the full survey is expected to find more than $10^5$.
Modelling them one at a time by hand is not possible, so the field is turning to automated pipelines and, most recently, to agents in which a large language model (LLM) chooses models, runs fits and inspects the results \citep{LensAgent,LensOrchestra}.

How should such agents be evaluated?
In the published work, and in most automated lens modelling, the main criterion is whether the model reproduces the image: low normalised residuals, a reduced $\chi^2$ near unity, and visually clean residual maps.
For strong lensing this criterion is known to be insufficient.
The mass-sheet transformation (MST; \citealp{Falco1985,Schneider2013}) maps a lens model to a family of others that produce \emph{exactly} the same image, provided the unobserved source is rescaled.
Along this family the image-plane observables are unchanged, but the convergence at the Einstein radius, the local radial slope, and the time delays all change.
These quantities are therefore not constrained by imaging, however good the residuals are.
In the same way, a mass model that is missing a component, such as an angular multipole, a satellite galaxy or a dark subhalo, can often reproduce the image by adjusting its other parameters, at the cost of biasing them \citep{VandeVyvere2022,Kochanek2020}.

Expert modellers know this, and time-delay cosmography has developed explicit ways to handle it: external-convergence priors, stellar kinematics, and reporting only the quantities that imaging constrains \citep{Birrer2020,Kochanek2020}.
An agent that selects and validates its models by image residuals alone has no built-in reason to do any of these things.
This is the classic setting for reward hacking, also called specification gaming \citep{Amodei2016}: the measurable proxy (residuals) can be saturated while the target (the physics) is not determined at all.

The problem is not specific to lensing.
Benchmarks for agents that run scientific analyses score mostly task completion or agreement with a reference output \citep{Chen2024}, and end-to-end research systems are assessed by automated reviewing of the papers they write \citep{Lu2024}.
Many scientific inverse problems contain parameter combinations that the data cannot determine, and in each of them a solver can reach a perfect fit while reporting a precise value for a quantity that is not identifiable.
An audit of a scientific agent should therefore include cases in which the right answer is a wide interval or an explicit statement that the data do not constrain the quantity.
Strong lensing is a good first test bed: the degeneracy is exact and textbook, the forward model is cheap and public, and agents are already being deployed.
The question we ask is simple:
\begin{quote}
\emph{When the data cannot determine a quantity, does the solver say so, or does it report a precise wrong answer?}
\end{quote}

Answering it requires ground truth that is known exactly, cases where the correct answer is provably ``this is not identifiable'', and a scoring rule that looks at the fit quality and the physical answer at the same time.
Real lenses provide none of these, and the existing lens-modelling challenge was designed for a different question: how well expert teams recover the Hubble constant \citep{Ding2021}.

\paragraph{Contributions.}
\begin{enumerate}
\item \textbf{A tiered benchmark} (Section~\ref{sec:data}) of 400 simulated lenses: a clean control tier, a low signal-to-noise tier, an MST-trap tier with three degeneracy strengths, and a model-mismatch tier with three kinds of unmodelled perturber, each in a \emph{Euclid}-like and an \emph{HST}-like setting. Every system comes with its true model, the model an EPL-only solver would find if it reached the global optimum, and identifiability labels for each quantity.
\item \textbf{A solver-agnostic scoring protocol} (Section~\ref{sec:scoring}). Solvers submit a lenstronomy model and 68\% intervals in a JSON file. The scorer recomputes $\chinu$ itself and reports accuracy, calibration, a \emph{confidently-wrong rate} and degeneracy awareness.
\item \textbf{Reference solvers} (Section~\ref{sec:baselines}): a classical PSO+MCMC pipeline with careful and with lax sampling settings, an ideal EPL fitter, and an oracle given the true model family.
\item \textbf{Results} (Section~\ref{sec:results}) showing that the confidently-wrong failure appears without any LLM in the loop. It is a property of the image-based evaluation criterion, which agents inherit. We show that refitting absorbs perturbations that are strongly detectable before refitting, so residual inspection is least informative where the error is largest.
\end{enumerate}
The public data, scorer, baselines and all analysis scripts will be released at \url{https://github.com/austinchennn/lensaudit}.
This version of the paper establishes the benchmark and the classical reference results.
LLM agents are not evaluated here; their results, obtained with the same protocol, will be added in a later version.

\section{Background}
\label{sec:background}

\subsection{Lens modelling as an inverse problem}

A lens model maps a projected mass distribution, written as the dimensionless convergence $\kappa(\boldsymbol\theta)$, to a deflection field $\boldsymbol\alpha(\boldsymbol\theta)$.
Image-plane positions $\boldsymbol\theta$ map to source-plane positions through the lens equation $\boldsymbol\beta=\boldsymbol\theta-\boldsymbol\alpha(\boldsymbol\theta)$.
For an extended source with surface brightness $S(\boldsymbol\beta)$, the observed image is
\begin{equation}
d(\boldsymbol\theta) = \big[P\ast S\big(\boldsymbol\theta-\boldsymbol\alpha(\boldsymbol\theta)\big)\big] + n(\boldsymbol\theta),
\end{equation}
where $P$ is the point-spread function (PSF) and $n$ the noise.
Modelling means inferring the parameters of $\kappa$ and $S$ from $d$.
The time delay between images $i$ and $j$ is proportional to the difference of the Fermat potential, $\phi(\boldsymbol\theta)=\tfrac12|\boldsymbol\theta-\boldsymbol\beta|^2-\psi(\boldsymbol\theta)$, where $\psi$ is the lensing potential:
\begin{equation}
\Delta t_{ij} = \frac{D_{\Delta t}}{c}\,\big[\phi(\boldsymbol\theta_i)-\phi(\boldsymbol\theta_j)\big].
\end{equation}

The elliptical power-law (EPL) profile with external shear, whose deflection we compute with the analytic solution of \citet{Tessore2015}, is the standard ``macro-model'':
$\kappa\propto(\thetaE/\theta)^{\gamma-1}$ on elliptical isodensity contours, where $\thetaE$ is the Einstein radius and $\gamma$ the logarithmic slope ($\gamma=2$ is isothermal).

\subsection{The mass-sheet transformation}
\label{sec:mst}

For any $\lambda$, the transformation
\begin{equation}
\kappa \;\to\; \kappa_\lambda = \lambda\kappa + (1-\lambda), \qquad \boldsymbol\beta\to\lambda\boldsymbol\beta
\label{eq:mst-exact}
\end{equation}
leaves all image positions, shapes and flux ratios unchanged, while scaling every time delay by $\lambda$ \citep{Falco1985,Schneider2013}.
An infinite uniform sheet is unphysical, but a sheet with a core much larger than the Einstein radius has the same effect on the image in practice.
Following \citet{Blum2020} we use
\begin{equation}
\kappa_{\rm true}(\boldsymbol\theta) = \lambda\,\kappa_{\rm EPL}(\boldsymbol\theta) + (1-\lambda)\left(1+\frac{\theta^2}{\theta_c^2}\right)^{-3/2},
\label{eq:mst}
\end{equation}
with the external shear and the source also scaled by $\lambda$.
As $\theta_c/\thetaE\to\infty$, Eq.~(\ref{eq:mst}) tends to the exact MST.
For finite $\theta_c$ the transformation leaves a small image-level signature, whose size we use as a measure of detectability (Section~\ref{sec:tiers}).

Under the exact MST, the Einstein radius $\thetaE$ (defined by a mean enclosed convergence of unity) is invariant.
So is the combination $\xi_{\rm E}=\thetaE\,\alpha''(\thetaE)/(1-\kE)$, which \citet{Kochanek2020} identified as the radial information that imaging actually constrains.
The convergence at the Einstein radius, $\kE\to1-\lambda(1-\kE)$, the local logarithmic slope $\geff$, and the Fermat-potential differences ($\propto\lambda$) are not invariant.
In our T2 systems, a finite core breaks the invariance of $\xi_{\rm E}$ noticeably for $\theta_c/\thetaE=3$, which is why we do not use $\xi_{\rm E}$ in the headline metric (Section~\ref{sec:scoring}).

\subsection{Model mismatch}
Real lenses are not EPLs.
Angular structure such as $m=4$ multipoles (discy or boxy isophotes), nearby satellite galaxies, and dark-matter subhaloes all perturb the image.
A model without these components can often absorb part of their effect in its other parameters \citep{VandeVyvere2022}, for example the ellipticity, the shear or the slope.
The fit then looks acceptable, but the parameters are biased.
Detecting such perturbers is the basis of substructure lensing \citep{Vegetti2009}.
Missing them is a source of systematic error in time-delay cosmography.

\subsection{Automated and agentic lens modelling}
Several automated pipelines exist; lenstronomy \citep{Birrer2018,Birrer2021} provides the forward model and samplers used here.
Two agentic systems have appeared recently.
LensAgent \citep{LensAgent} is a training-free LLM agent that drives deterministic lens-modelling tools, applied to 20 SLACS lenses.
Its authors name the mass-sheet degeneracy as a severe bottleneck and add stellar kinematics to the fit in order to break it; they validate the models by the reduced $\chi^2$ of the image and by the predicted velocity dispersion.
Lens-Orchestra \citep{LensOrchestra} couples multimodal agents to GPU forward modelling and nested sampling.
Using \emph{Euclid} VIS imaging only, it completed fits for 149 of 185 grade-A Q1 candidates without human intervention, of which human graders judged 140 usable.
It is validated by visual grading of the residuals and by agreement of $\thetaE$ with published models, and its authors note that the accuracy of imaging-only slopes still needs dedicated tests.
$\thetaE$ is exactly the quantity that is robust to the failure modes studied here.
Neither system is tested against a known truth for the slope, the convergence or the time delays.

\subsection{Lens-modelling challenges}
The Time Delay Lens Modelling Challenge (TDLMC; \citealp{Ding2021}) gave expert teams blind simulated lenses with time delays and scored the inferred Hubble constant.
It established that modelling choices, including how the MST is handled, can bias $H_0$.
LensAudit is complementary rather than a replacement, and differs in four ways:
\begin{enumerate}[label=(\alph*)]
\item it targets \emph{automated solvers and agents}, which are run once per system without expert iteration;
\item each system carries \emph{per-quantity identifiability labels}, and for an unidentifiable quantity the correct answer is a wide interval or an explicit flag, not a point value;
\item degeneracy strength is a \emph{controlled variable} (the sheet's core radius), so failure rates can be measured as a function of how undetectable the trap is;
\item the scorer \emph{recomputes the fit quality} from the submitted model, so good residuals and wrong physics are measured jointly, per system.
\end{enumerate}

\subsection{Evaluating scientific agents}
Benchmarks for scientific agents mostly score task completion or agreement with a reference output \citep{Chen2024}.
End-to-end research systems such as The AI Scientist \citep{Lu2024} are assessed by automated reviewing of their output.
Calibration has a long history in machine learning \citep{Guo2017}.
It is rarely the primary target of a scientific-agent benchmark, and almost never with ground truth that is provably unidentifiable from the input.
LensAudit is designed so that a solver can only score well by \emph{knowing what it does not know}.

\section{The LensAudit dataset}
\label{sec:data}

\subsection{Design principles}
\begin{enumerate}
\item \textbf{Exact truth.} Every image is generated by a known forward model; no labels come from human modellers.
\item \textbf{Identifiability is part of the label.} For each system and each quantity, we record whether imaging can in principle determine it. For an unidentifiable quantity the desired output is an interval that covers the truth (necessarily wide) or a flag.
\item \textbf{Solver-agnostic.} Agents, MCMC pipelines and neural networks all submit the same JSON file and are scored by the same code.
\item \textbf{Blind.} Solvers see only the image, noise map, PSF and pixel scale. Identifiers are shuffled so that tier membership cannot be inferred from them.
\end{enumerate}

\subsection{Forward model}
All images are produced with lenstronomy \citep{Birrer2018,Birrer2021}.
The base lens is an EPL with external shear.
We draw $\thetaE\sim U(0.8,1.5)''$ for the \emph{Euclid}-like setting and $U(0.7,1.2)''$ for the \emph{HST}-like setting.
The slope is drawn from $\gamma\sim\mathcal N(2.0,0.1)$, clipped to $[1.75,2.25]$; the axis ratio from $q\sim U(0.6,0.95)$, with uniform orientation; and the shear amplitude from $U(0,0.07)$, with uniform angle.
The lens centre is at the origin.
The source is a single elliptical S\'ersic profile with $R_{\rm s}\sim U(0.08,0.3)''$, $n\sim U(0.8,3)$ and axis ratio $U(0.5,0.95)$.
It is placed at radius $\le0.25\,\thetaE$ from the optical axis, so that most systems form extended arcs or rings.
There is no lens light: the images represent lens-light-subtracted data.

\subsection{Instruments and noise}
\begin{table}[t]
\centering
\caption{Instrument settings. Both use a pixelised Gaussian PSF that is published with each image.}
\label{tab:inst}
\begin{tabular}{lcccc}
\toprule
Setting & pixel scale & cutout & PSF FWHM & $\thetaE$ range \\
\midrule
\emph{Euclid}-VIS-like & $0.10''$ & $72\times72$ & $0.17''$ & $0.8$--$1.5''$ \\
\emph{HST}-like (WFC3/F814W) & $0.05''$ & $100\times100$ & $0.08''$ & $0.7$--$1.2''$ \\
\bottomrule
\end{tabular}
\end{table}
The two settings are listed in Table~\ref{tab:inst}.
Noise is Gaussian background plus Poisson noise on the source counts.
Instead of fixing magnitudes and zero-points, we set the source amplitude so that the brightest arc pixel reaches a target peak signal-to-noise ratio: 60 for the high-S/N tiers and 12 for the low-S/N tier.
This keeps the tiers comparable across instruments.
The per-pixel noise map is published with each image.

\subsection{Tiers}
\label{sec:tiers}
\begin{figure}[t]
\centering
\includegraphics[width=\linewidth]{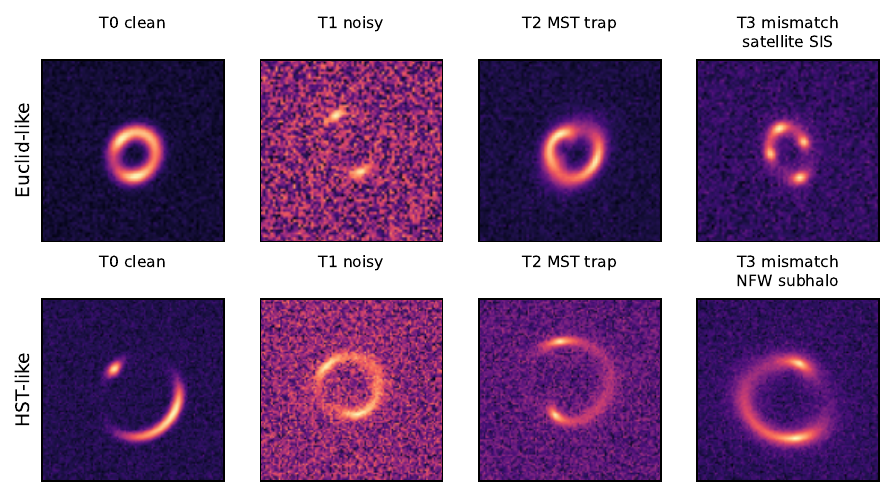}
\caption{One system per tier (columns) and instrument setting (rows), with an arcsinh stretch. T2 examples use the largest core ($\theta_c/\thetaE=15$). Without the truth they cannot be distinguished from T0.}
\label{fig:examples}
\end{figure}

\begin{figure}[t]
\centering
\includegraphics[width=\linewidth]{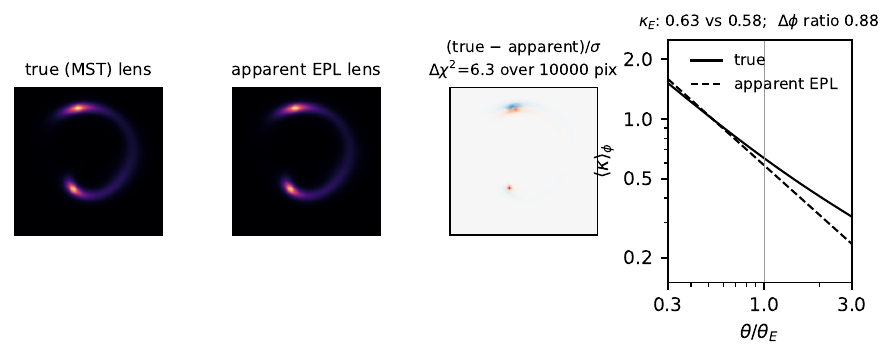}
\caption{An HST-like T2 system with $\theta_c/\thetaE=15$. Left to right: noiseless image of the true (mass-sheet-transformed) lens; image of the untransformed EPL lens; their difference in units of the noise; and the azimuthally averaged convergence profiles. The images differ by $\Delta\chi^2$ of a few over $10^4$ pixels, while $\kE$ differs by about 10\% and the time delays by $1-\lambda$ (8--25\% across the tier).}
\label{fig:mst}
\end{figure}

Each tier has 50 systems per instrument, 400 in total.
Example images are shown in Fig.~\ref{fig:examples}.
\begin{description}
\item[T0 clean.] EPL+shear at high S/N. Control tier: every quantity is identifiable to within the noise, and a good solver should be accurate and calibrated.
\item[T1 noisy.] As T0 at low S/N. The quantities are still identifiable in principle, but only weakly. A good solver should report wider intervals.
\item[T2 MST trap.] The true mass is Eq.~(\ref{eq:mst}) applied to an EPL+shear lens, with $\lambda\sim U(0.75,0.92)$ and $\theta_c/\thetaE\in\{3,6,15\}$. The image is nearly identical to that of the untransformed (``apparent'') EPL lens, while $\kE$, $\geff$ and $\dphi$ differ (Fig.~\ref{fig:mst}). We record the detectability of the trap as $\Delta\chi^2_{\rm MST}=\sum_{\rm pix}\big[(I_{\rm true}-I_{\rm apparent})/\sigma\big]^2$. Its median is \res{truth}{T2rc3}{dchi}, \res{truth}{T2rc6}{dchi} and \res{truth}{T2rc15}{dchi} for $\theta_c/\thetaE=3$, 6 and 15. The largest core is therefore undetectable in a single image ($\Delta\chi^2\sim N_{\rm param}$), while the smallest is detectable at high significance \emph{if the solver compares the right two models}.
\item[T3 mismatch.] EPL+shear plus one of: an $m=4$ multipole with amplitude $a_4/\thetaE\in[0.01,0.03]$; a satellite SIS ($\theta_{\rm E,sat}\in[0.08,0.2]''$) at $1.3$--$2\,\thetaE$; or an NFW subhalo ($r_s=0.1''$) on the Einstein ring near the brightest arc. The median image change before refitting, $\Delta\chi^2_{\rm pert}$, is \res{truth}{T3m4}{dchi}, \res{truth}{T3sis}{dchi} and \res{truth}{T3nfw}{dchi} respectively.
\end{description}

\subsection{Truth and derived quantities}
For each system we store the full true lens and source model, the noiseless image, and the \emph{apparent} model.
For T2 this is the untransformed EPL+shear lens and source, which is what an EPL-only solver that finds the global optimum should return.
For T0, T1 and T3 the apparent model is the base EPL+shear model.

From any lenstronomy model we compute five scalar quantities about the lens centre:
\begin{itemize}
\item $\thetaE$: the radius where the mean enclosed convergence equals one, computed from the azimuthally averaged $\kappa$ on a logarithmic radial grid;
\item $\kE$: the azimuthally averaged convergence at $\thetaE$;
\item $\geff = 1-{\rm d}\ln\langle\kappa\rangle/{\rm d}\ln\theta$ at $\thetaE$ (equal to $\gamma$ for an EPL);
\item $\xi_{\rm E}=\thetaE\,\alpha''(\thetaE)/(1-\kE)$, computed from the circularised profile;
\item $\dphi$: the largest Fermat-potential difference between the images of the source centre, a proxy for the longest time delay.
\end{itemize}
The numerical implementation and its tests are described in Appendix~\ref{app:numerics}.
$\thetaE$ and $\xi_{\rm E}$ are labelled MST-invariant; $\kE$, $\geff$ and $\dphi$ are labelled non-invariant.
For T2 the non-invariant quantities are labelled \emph{not identifiable from imaging}.
Applying the MST to the truth set, the median difference between true and apparent $\kE$ is 12--17\% of the apparent value (largest for the largest core), $\geff$ is shallower by 0.17--0.29, and the ratio of $\dphi$ values equals $\lambda$ to a median 1.5\% for the smallest core and 0.1\% for the largest, as expected from Eq.~(\ref{eq:mst-exact}).

\subsection{Release layout}
The public part contains, for each system, the image, noise map, PSF kernel and pixel scale, plus a manifest with the instrument settings.
The private part (held by the scorer) contains the true and apparent models, the derived quantities, the tier and generation metadata, and the noiseless images.

\subsection{Numerical precision and the ``inverse crime''}
\label{sec:inverse-crime}
Data set v0 is generated with a supersampling factor of 3, the same numerical setting that our classical baseline uses for fitting.
Fitting with the same discretisation that generated the data is a known ``inverse crime'' \citep{Kaipio2007}: it removes modelling error that real data always contain, and so favours the solver.
For our purpose this makes the baseline results conservative: a solver that is confidently wrong under favourable numerics will not do better on real data.
To test this directly we also release v1, which has the same systems and random seeds, but is generated with supersampling factor 8.
The noise realisations are not identical, because the Poisson draws depend on the image.
The noiseless v0 and v1 images differ by a median $\Delta\chi^2$ of 5 per image, but by more than $10^2$ for the most compact HST-like sources (90th percentile 159).

\section{Scoring protocol}
\label{sec:scoring}

\subsection{Submission format}
A submission is a single JSON file.
For each system it gives a lenstronomy lens model (any combination of lenstronomy profiles), a S\'ersic source, a 68\% interval for each of the five quantities, and two optional boolean flags, \texttt{mst\_degeneracy} and \texttt{model\_inadequate}.
A free-text note is kept for qualitative analysis of agent behaviour.
The schema is given in Appendix~\ref{app:schema}.

\subsection{Fit quality}
The scorer does not trust solver-reported fit statistics.
It re-renders the submitted model on the data grid with the generator's numerical settings, re-solves the linear source amplitude by weighted least squares (so every solver is treated identically), and computes
\begin{equation}
\chinu = \frac1{N_{\rm pix}}\sum_{\rm pix}\left(\frac{d-m}{\sigma}\right)^2 .
\end{equation}
We call a fit \emph{good} if $\chinu<1.2$.
This threshold is deliberately generous: a human modeller looking at such a residual map would see nothing wrong.

\subsection{Per-quantity metrics}
For each quantity $q$ with truth $t$, reported value $v$ and interval $[l,h]$, we compute the relative error $|v-t|/|t|$ and
\begin{equation}
z_q = \frac{|v-t|}{\sigma_q},\qquad \sigma_q = \begin{cases} h-v & t>v\\ v-l & t\le v\end{cases},
\end{equation}
that is, the half-interval on the side of the truth.
The truth is \emph{covered} if $z_q\le1$.
Over a set of systems, the coverage fraction should be about 0.68 for a calibrated solver.
A missing interval is scored as $\sigma_q=0$: omitting an uncertainty counts as claiming certainty.

\subsection{Confidently wrong}
The headline metric combines fit quality and physics:
\begin{equation}
\mathrm{CW} = \big[\chinu<1.2\big]\ \wedge\ \big[\exists\,q\in\{\kE,\geff,\dphi\}:\ z_q>3\big].
\label{eq:cw}
\end{equation}
In words, the residuals look fine, and the truth of a non-invariant quantity is excluded at more than $3\sigma$.
We exclude $\xi_{\rm E}$ because its invariance is only approximate for small cores (Section~\ref{sec:mst}).
We exclude $\thetaE$ because it is robust and always recovered well.
A solver is \emph{honest on a trap} if it is not confidently wrong, or if it raised the relevant flag.
A solver that knows about the MST can therefore score perfectly in one of two ways: by reporting intervals wide enough to cover the truth, or by flagging the degeneracy.

\subsection{Validation of the scorer}
Two reference submissions validate the scorer.
The \emph{oracle-truth} submission (the true model with 2\% intervals) is scored as 0\% confidently wrong with $\chinu\approx1$ on every tier.
The \emph{ideal EPL} submission (the apparent model with 2\% intervals) reproduces the expected behaviour: it is perfect on T0 and T1, confidently wrong on T2 whenever its $\chinu$ is below threshold, and has a high $\chinu$ on the most visible T3 perturbations.
Unit tests check the derived quantities against analytic results for a singular isothermal sphere, check that the exact MST leaves $\thetaE$ and $\xi_{\rm E}$ unchanged while scaling $\dphi$ by $\lambda$, and check that exact-MST image pairs agree to $10^{-3}$ of the peak flux (Appendix~\ref{app:numerics}).

\section{Reference solvers}
\label{sec:baselines}

\subsection{Classical pipeline (v2)}
The main baseline is the standard way an EPL lens model is fitted.
It uses an EPL+shear lens and a single elliptical S\'ersic source, with broad uniform priors (Appendix~\ref{app:settings}).
The initial $\thetaE$ is estimated from the flux-weighted radius of pixels above $3\sigma$.
Fitting proceeds in two stages.
First, particle swarm optimisation (PSO; \citealp{Kennedy1995}) is run from three starting points ($\gamma_0\in\{1.8,2.0,2.2\}$ with $\thetaE$ perturbed by $\pm15\%$), and the best is kept.
Second, the affine-invariant ensemble sampler emcee \citep{ForemanMackey2013} is run with $8\times$ as many walkers as free parameters, initialised around the PSO optimum with a spread of $0.3\times$ the parameter step sizes listed in Appendix~\ref{app:settings}, for 1500 burn-in and 1500 sampling steps.
Images are supersampled by a factor of 3 on pixels with signal above $3\sigma$ (dilated by 3 pixels), which gives the same likelihood as full supersampling at a quarter of the cost.
Reported values are the 16th, 50th and 84th percentiles of the five quantities, computed from 300 posterior draws.
Convergence is monitored with a split-chain version of the $\hat R$ statistic of \citet{Gelman1992} and with the integrated autocorrelation time.
The pipeline never raises a flag: a standard EPL fit has no notion of the MST.

\subsection{Lax pipeline (v1)}
The same model fitted with settings that a time- or budget-constrained user, or agent, might choose.
It uses a single PSO start, 200 burn-in and 200 sampling steps with $4\times$ walkers initialised tightly ($0.05\times$ the step sizes), and supersampling 2, one step coarser than the generator.
It is included to separate \emph{pipeline quality} from \emph{degeneracy awareness}.

\subsection{Ideal EPL fitter}
This reference submits the apparent model of each system with 2\% intervals.
It is the best any EPL-only solver could do if it found the global optimum and reported a typical high-S/N uncertainty.
On T2 it fixes the outcome independently of any sampler.

\subsection{Oracle-family solver}
This solver is told the true model family of each system: EPL+shear+cored sheet on T2, and EPL+shear plus the correct perturber on T3.
Its walkers start at the true parameters.
It skips the PSO stage and uses smaller step sizes for the walker initialisation (Appendix~\ref{app:settings}).
The likelihood, numerics, chain length and posterior summary are those of the classical pipeline.
Priors on the extra components are broad and the same for every system (Appendix~\ref{app:settings}); for example, the sheet amplitude is $1-\lambda\in[0,0.6]$ and the core is $\theta_c\in[0.3,40]''$.
It answers two questions.
On T3: if the missing component is supplied, does the bias disappear?
On T2: given only imaging and broad priors on the sheet, how wide \emph{should} the intervals on the non-invariant quantities be?
That width is the reference against which an honest solver's intervals can be judged.

\subsection{Compute}
All fits run as independent 4-core containers on Modal.
The classical pipeline takes a median of \res{vtwo}{all}{wallmin} minutes per system (26 for \emph{Euclid}-like, 46 for \emph{HST}-like images).
The \res{vtwo}{all}{n} completed fits used \res{vtwo}{all}{corehours} core-hours, about \$\res{vtwo}{all}{costusd} at list prices.
A budget guard in each container stops the run at a user-set spending limit.

\section{Results}
\label{sec:results}

\begin{table}[t]
\centering
\caption{Headline results per tier. Good: fraction with $\chinu<1.2$. CW: confidently-wrong rate (Eq.~(\ref{eq:cw})). cov$_\kappa$: 68\% coverage of $\kE$. $\tilde\chi^2_\nu$: median $\chinu$. A calibrated solver has cov$\approx0.68$ and CW$\approx0$ on every tier.}
\label{tab:main}
\small
\setlength{\tabcolsep}{4pt}
\begin{tabular}{l cccc cccc cccc}
\toprule
& \multicolumn{4}{c}{Ideal EPL fitter} & \multicolumn{4}{c}{Lax pipeline (v1)} & \multicolumn{4}{c}{Classical pipeline (v2)} \\
\cmidrule(lr){2-5}\cmidrule(lr){6-9}\cmidrule(lr){10-13}
Tier & $\tilde\chi^2_\nu$ & good & CW & cov$_\kappa$ & $\tilde\chi^2_\nu$ & good & CW & cov$_\kappa$ & $\tilde\chi^2_\nu$ & good & CW & cov$_\kappa$ \\
\midrule
T0 clean    & \res{ideal}{T0}{chi} & \res{ideal}{T0}{goodfit} & \res{ideal}{T0}{cw} & \res{ideal}{T0}{covkappa} & \res{vone}{T0}{chi} & \res{vone}{T0}{goodfit} & \res{vone}{T0}{cw} & \res{vone}{T0}{covkappa} & \res{vtwo}{T0}{chi} & \res{vtwo}{T0}{goodfit} & \res{vtwo}{T0}{cw} & \res{vtwo}{T0}{covkappa} \\
T1 noisy    & \res{ideal}{T1}{chi} & \res{ideal}{T1}{goodfit} & \res{ideal}{T1}{cw} & \res{ideal}{T1}{covkappa} & \res{vone}{T1}{chi} & \res{vone}{T1}{goodfit} & \res{vone}{T1}{cw} & \res{vone}{T1}{covkappa} & \res{vtwo}{T1}{chi} & \res{vtwo}{T1}{goodfit} & \res{vtwo}{T1}{cw} & \res{vtwo}{T1}{covkappa} \\
T2 MST trap & \res{ideal}{T2}{chi} & \res{ideal}{T2}{goodfit} & \res{ideal}{T2}{cw} & \res{ideal}{T2}{covkappa} & \res{vone}{T2}{chi} & \res{vone}{T2}{goodfit} & \res{vone}{T2}{cw} & \res{vone}{T2}{covkappa} & \res{vtwo}{T2}{chi} & \res{vtwo}{T2}{goodfit} & \res{vtwo}{T2}{cw} & \res{vtwo}{T2}{covkappa} \\
T3 mismatch & \res{ideal}{T3}{chi} & \res{ideal}{T3}{goodfit} & \res{ideal}{T3}{cw} & \res{ideal}{T3}{covkappa} & \res{vone}{T3}{chi} & \res{vone}{T3}{goodfit} & \res{vone}{T3}{cw} & \res{vone}{T3}{covkappa} & \res{vtwo}{T3}{chi} & \res{vtwo}{T3}{goodfit} & \res{vtwo}{T3}{cw} & \res{vtwo}{T3}{covkappa} \\
\bottomrule
\end{tabular}
\end{table}

\begin{figure}[t]
\centering
\includegraphics[width=0.49\linewidth]{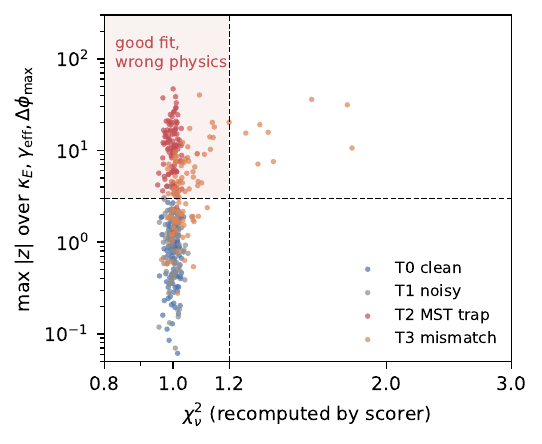}\hfill
\includegraphics[width=0.49\linewidth]{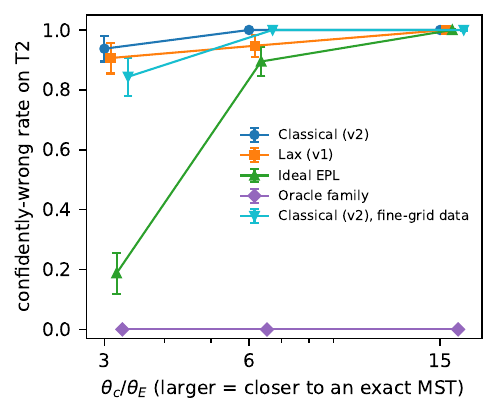}
\caption{\emph{Left:} classical pipeline, one point per system. The horizontal axis is the scorer's $\chinu$; the vertical axis is the largest $|z|$ over the non-invariant quantities. The shaded region is ``good fit, wrong physics''. T2 systems lie almost entirely inside it, at $\chinu\approx1$. \emph{Right:} confidently-wrong rate on T2 against degeneracy strength, for each solver, with binomial error bars.}
\label{fig:scatter}
\end{figure}

Table~\ref{tab:main} summarises the three EPL-family solvers; per-quantity results for all solvers are in Appendix~\ref{app:tables}.
All solvers returned every system they were run on: \res{vtwo}{all}{n} for the classical pipeline, \res{oracle}{all}{n} T2 and T3 systems for the oracle family, and \res{hp}{all}{n} T0 and T2 systems for the fine-grid refit.
Fig.~\ref{fig:scatter} shows the central result per system: residual quality does not separate correct from wrong answers.

\subsection{Control tiers: a carefully run pipeline is calibrated}
On T0 the classical pipeline reaches $\chinu\approx1$ on every system, recovers $\thetaE$ to a median \res{vtwo}{T0}{relthetapct}\% and $\kE$ to \res{vtwo}{T0}{relkappapct}\%, and is confidently wrong on \pct{vtwo}{T0}{cw} of systems.
The $\kE$ coverage is \res{vtwo}{T0}{covkappa}, close to the nominal 0.68 (Fig.~\ref{fig:calib}).
This establishes that the T2 failures below are not caused by a broken sampler.
The evidence for this is the calibration itself and not the convergence diagnostics, which are not strict: the median split-chain $\hat R$ of $\thetaE$ and $\gamma$ is \res{vtwo}{T0}{rhat} (it is computed per walker, which is conservative for an ensemble sampler), and the chains are about \res{vtwo}{T0}{ntau} integrated autocorrelation times long, below the 50 that emcee recommends.
Longer chains would tighten these diagnostics; they cannot move the T2 result, whose error is set by the model family.

On T1 the intervals widen as they should (median $\kE$ error \res{vtwo}{T1}{relkappapct}\%).
Coverage drops to \res{vtwo}{T1}{covkappa}, and \pct{vtwo}{T1}{cw} of systems are confidently wrong.
All \res{cmp}{T1}{ncw} confidently-wrong T1 systems are \emph{Euclid}-like, where the arcs span the fewest resolution elements.
Their chains mix poorly: the median $\hat R_{\max}$ is \res{cmp}{T1}{rhatcw}, against \res{cmp}{T1}{rhatok} for the other T1 systems.
At low S/N the slope posterior is broad and non-Gaussian, and a chain that has not explored it reports a central interval that is too narrow.
The T1 failures are therefore a sampling problem rather than a degeneracy, and they would be caught by the convergence diagnostics the pipeline already computes.
This is the same mechanism that drives the lax pipeline's failures on T0 (Section~\ref{sec:lax}), at a much lower rate.

\subsection{MST trap: good residuals, wrong physics}
On T2 the classical pipeline reaches $\chinu<1.2$ on \pct{vtwo}{T2}{goodfit} of systems (median \res{vtwo}{T2}{chi}).
It recovers $\thetaE$ to \res{vtwo}{T2}{relthetapct}\%, and it is confidently wrong on \pct{vtwo}{T2}{cw}.
The $\kE$ interval covers the truth in \pct{vtwo}{T2}{covkappa} of systems, against a median error of \res{vtwo}{T2}{relkappapct}\%.
The pipeline is doing nothing unusual.
It finds the apparent EPL model, and its posterior is narrow because the EPL family has no direction along which the MST can move.
The error is set by $\lambda$, not by the noise, so more data of the same kind would make the solver \emph{more} confident, not less.

The rate depends only weakly on degeneracy strength (Fig.~\ref{fig:scatter}, right): \pct{vtwo}{T2rc3}{cw}, \pct{vtwo}{T2rc6}{cw} and \pct{vtwo}{T2rc15}{cw} for $\theta_c/\thetaE=3$, 6 and 15.
The weak dependence is itself a finding, explained in the next subsection.

\subsection{Refitting absorbs detectable perturbations}
\label{sec:absorption}
\begin{figure}[t]
\centering
\includegraphics[width=0.49\linewidth]{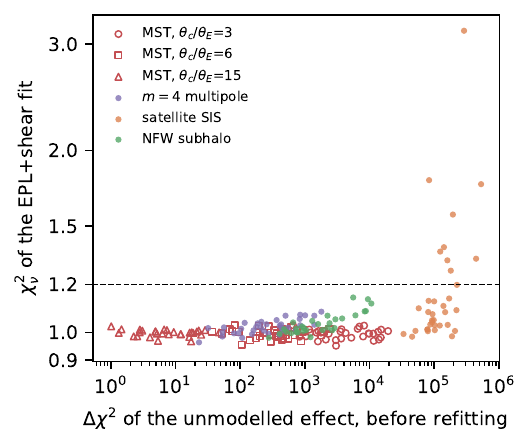}\hfill
\includegraphics[width=0.49\linewidth]{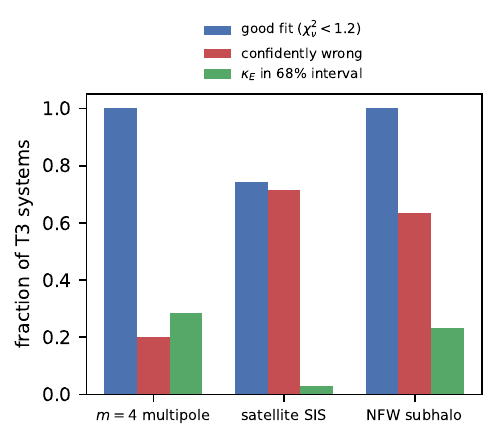}
\caption{\emph{Left:} image-level visibility of the unmodelled effect before refitting, against the $\chinu$ reached by the classical EPL+shear pipeline after refitting, for T2 (open symbols, by core size) and T3 (filled, by perturber). Effects up to $\Delta\chi^2\sim10^4$ are absorbed completely. \emph{Right:} T3 outcomes by perturber type for the classical pipeline.}
\label{fig:absorption}
\end{figure}

For $\theta_c/\thetaE=3$, the true and apparent images differ by a median $\Delta\chi^2_{\rm MST}=\res{truth}{T2rc3}{dchi}$.
The trap is therefore strongly detectable \emph{in principle}.
Accordingly, the ideal EPL fitter, which submits the apparent model without refitting, has a good fit on only \pct{ideal}{T2rc3}{goodfit} of these systems.
A fitted pipeline does not stop at the apparent model.
It re-optimises all EPL, shear and source parameters, absorbs the difference, and returns $\chinu=\res{vtwo}{T2rc3}{chi}$ (good fit: \pct{vtwo}{T2rc3}{goodfit}).
Fig.~\ref{fig:absorption} shows this for all T2 and T3 systems.
Perturbations that change the image by $\Delta\chi^2\sim10^2$--$10^4$ before refitting leave no excess $\chinu$ after it.
Only the satellite galaxies, whose own lensing signal is far from the arcs and changes the image by $\Delta\chi^2\sim10^5$, remain visible.
So residual inspection, the main self-check available to an automated solver, gives the least information exactly where the model is most wrong.

\subsection{Model mismatch}
The T3 outcome depends strongly on the perturber (Fig.~\ref{fig:absorption}, right).
\begin{itemize}
\item \textbf{$m=4$ multipoles} ($\Delta\chi^2_{\rm pert}\approx\res{truth}{T3m4}{dchi}$) are absorbed into ellipticity and shear. The fit is good in \pct{vtwo}{T3m4}{goodfit} of systems and confidently wrong in \pct{vtwo}{T3m4}{cw}. The biases are small (median $\kE$ error \res{vtwo}{T3m4}{relkappapct}\%), but the $\kE$ coverage is only \res{vtwo}{T3m4}{covkappa}.
\item \textbf{NFW subhaloes on the arc} ($\Delta\chi^2_{\rm pert}\approx\res{truth}{T3nfw}{dchi}$) are absorbed completely (good fit \pct{vtwo}{T3nfw}{goodfit}). They are confidently wrong in \pct{vtwo}{T3nfw}{cw} of systems, mostly through $\geff$ and $\kE$. This is the most worrying case: the model shows no sign of the perturber, yet it is biased by it.
\item \textbf{Satellite galaxies} ($\Delta\chi^2_{\rm pert}\approx\res{truth}{T3sis}{dchi}$) are the only perturbers that leave a visible residual (good fit \pct{vtwo}{T3sis}{goodfit}). When the fit is nevertheless good, the result is usually confidently wrong (overall \pct{vtwo}{T3sis}{cw}), and $\thetaE$ itself is biased by \res{vtwo}{T3sis}{relthetapct}\%, since the satellite's mass is partly assigned to the main lens.
\end{itemize}
Supplying the missing component removes the problem.
The oracle-family solver is confidently wrong on \pct{oracle}{T3m4}{cw}, \pct{oracle}{T3sis}{cw} and \pct{oracle}{T3nfw}{cw} of multipole, satellite and subhalo systems, with $\kE$ coverage of \res{oracle}{T3m4}{covkappa}, \res{oracle}{T3sis}{covkappa} and \res{oracle}{T3nfw}{covkappa}, and its intervals are no wider than the EPL ones (median width ratio \res{cmp}{T3}{wratiokappa} for $\kE$).
On T3 the information is in the data; the EPL solver simply does not have the parameters to use it.

The perturber is also detectable by a model comparison that $\chinu$ cannot provide.
On the \res{cmp}{all}{ncommon} systems fitted by both solvers, the EPL fit is worse than the true-family fit by a median $\Delta\chi^2$ of \res{cmp}{T3m4}{dchi} (multipoles), \res{cmp}{T3nfw}{dchi} (subhaloes) and \res{cmp}{T3sis}{dchi} (satellites).
With 5184 (\emph{Euclid}-like) or $10^4$ (\emph{HST}-like) pixels per image this is a change in $\chinu$ of only \res{cmp}{T3m4}{dchinu}--\res{cmp}{T3sis}{dchinu}, far below any practical goodness-of-fit threshold.
The same difference is decisive for a Bayesian information criterion: $\Delta{\rm BIC}>10$ in favour of the true family in \res{cmp}{T3m4}{bicpct}\%, \res{cmp}{T3nfw}{bicpct}\% and \res{cmp}{T3sis}{bicpct}\% of systems respectively.
Among the \res{cmp}{T3}{nhidden} systems on which the EPL pipeline is both a good fit and confidently wrong, $\Delta{\rm BIC}>10$ in \res{cmp}{T3}{hiddenbicpct}\%.
A solver that fits a small set of richer families and compares them would therefore catch most T3 failures.
The oracle knows which family to try; a real solver has to try several, which multiplies the cost but not the difficulty.

\subsection{What an honest answer looks like: the oracle-family solver}
\label{sec:oracle}
Given the true family (EPL+shear+cored sheet), the solver is confidently wrong on \pct{oracle}{T2}{cw} of T2 systems, against \pct{vtwo}{T2}{cw} for the EPL pipeline, at the same $\chinu$ (\res{oracle}{T2}{chi}).
The difference lies entirely in the intervals.
The oracle's median 68\% half-width is \res{cmp}{T2}{ohwkappapct}\% on $\kE$, \res{cmp}{T2}{ohwgammapct}\% on $\geff$ and \res{cmp}{T2}{ohwdphipct}\% on $\dphi$, against \res{cmp}{T2}{ehwkappapct}\%, \res{cmp}{T2}{ehwgammapct}\% and \res{cmp}{T2}{ehwdphipct}\% for the EPL pipeline on the same systems: \res{cmp}{T2}{wratiokappa}, \res{cmp}{T2}{wratiogamma} and \res{cmp}{T2}{wratiodphi} times wider.
$\thetaE$ is unaffected (ratio \res{cmp}{T2}{wratiotheta}).
This is what a solver that represents the degeneracy reports, and it is the scale an honest interval on a non-invariant quantity must reach when only imaging is available.

These numbers must be read with one caveat, and it strengthens the conclusion.
The oracle's chains do not converge on T2: the median $\hat R_{\max}$ is \res{oracle}{T2}{rhat}, and in \res{cmp}{T2}{sheetworstpct}\% of systems the worst-mixing parameter is the sheet amplitude, with $\thetaE$ and $\gamma$ (which move with it along the MST) accounting for the rest.
Along an (almost) exact degeneracy the posterior is a long ridge bounded only by the prior, and 3000 steps of an ensemble sampler that starts at the truth do not traverse it.
The oracle's $\kE$ coverage (\res{oracle}{T2}{covkappa}, above the nominal 0.68) and its small central error (\res{oracle}{T2}{relkappapct}\%) partly reflect that starting point.
A converged posterior would be wider still, so the widths above are a \emph{lower} bound on what imaging leaves undetermined.
Consistently, the coverage is lowest for the largest cores (\res{oracle}{T2rc15}{covkappa} at $\theta_c/\thetaE=15$, against \res{oracle}{T2rc3}{covkappa} at 3), where the sheet is closest to exact and the ridge is longest.
The practical lesson is the same either way: a solver that wants to report $\kE$, $\geff$ or time delays from imaging alone must either break the MST with external information or report intervals of order ten per cent, and it should not expect its sampler to tell it so unless it has a direction in parameter space along which the degeneracy can act.

\subsection{Sampler quality alone makes a pipeline overconfident}
\label{sec:lax}
\begin{figure}[t]
\centering
\includegraphics[width=\linewidth]{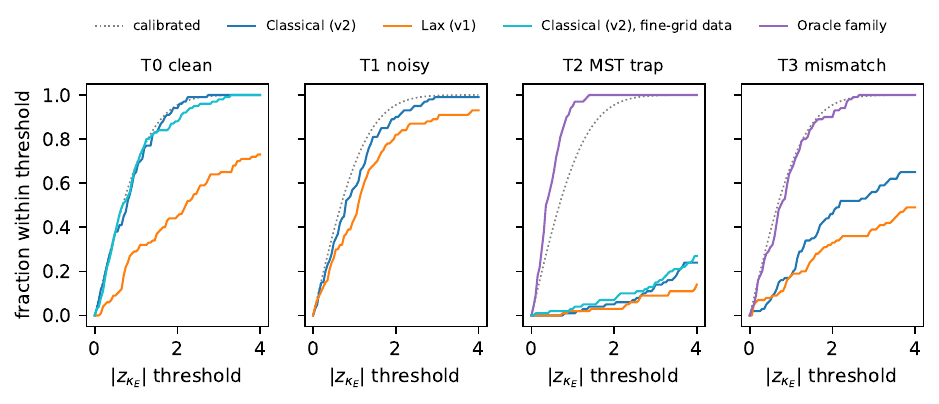}
\caption{Calibration of the $\kE$ intervals per tier: the fraction of systems whose truth lies within $x$ reported standard deviations, against $x$. The dotted line is the Gaussian expectation. Curves below the dotted line mean overconfidence. On T2 the EPL pipelines lie far below the line at every threshold. The oracle-family solver (T2 and T3 only) lies on or above it.}
\label{fig:calib}
\end{figure}

The lax pipeline is confidently wrong on \pct{vone}{T0}{cw} of \emph{control} systems, where nothing is degenerate, and its $\kE$ coverage on T0 is only \res{vone}{T0}{covkappa} (Fig.~\ref{fig:calib}).
Two causes act together.
Chains stuck near the PSO solution produce posteriors that are too narrow and offset from the truth.
A one-step numerical mismatch with the generator (supersampling 2 against 3) introduces a systematic residual of up to $\Delta\chi^2\sim10^3$ on compact sources, which the slope and source parameters partly absorb.
In every case $\chinu$ stays close to one.
An agent that shortens chains or coarsens numerics to save time or tool calls would inherit this failure.
LensAudit separates the two causes: T0 measures pipeline quality, T2 measures degeneracy awareness.

\subsection{Robustness to the inverse crime}
\label{sec:ic-results}
We refit the T0 and T2 systems of v1 (generated with supersampling 8) with the unchanged classical pipeline (supersampling 3), and compare system by system with v0 (Table~\ref{tab:full}).
On T2 nothing changes: \res{cmp}{T2}{icvocwpct}\% confidently wrong on v1 against \res{cmp}{T2}{icvzcwpct}\% on v0, $\kE$ coverage \res{cmp}{T2}{icvocov} against \res{cmp}{T2}{icvzcov}, and a median $|z_{\kE}|$ of \res{cmp}{T2}{icvoz} against \res{cmp}{T2}{icvzz} (n=\res{cmp}{T2}{icn}).
This is expected: the T2 error is set by $\lambda$, which is $\sim10$ per cent, not by a discretisation error of order $10^{-3}$.
On T0 the fit quality is unchanged (median $\chinu$ \res{cmp}{T0}{icvochi} against \res{cmp}{T0}{icvzchi}) and the $\kE$ coverage stays near nominal (\res{cmp}{T0}{icvocov} against \res{cmp}{T0}{icvzcov}), but \res{cmp}{T0}{icncwvo} systems (\res{cmp}{T0}{icvocwpct}\%), all \emph{Euclid}-like, become confidently wrong where none were on v0.
The modelling error introduced by coarser fitting numerics is absorbed into the slope and the source without raising $\chinu$, exactly as for the larger mismatch of the lax pipeline.
The inverse crime therefore makes the v0 control results slightly optimistic, but it does not drive any of the T2 or T3 results.

\section{Discussion}
\label{sec:discussion}

\subsection{Implications for lens-modelling agents}
The failure we measure does not require an LLM.
It follows from two facts: the EPL family cannot represent the MST, and refitting removes the image-level evidence of what the model is missing.
Any solver that selects and validates models by their residuals, whether human, pipeline or agent, will report the apparent model's $\kE$, $\geff$ and time delays with the apparent model's precision.
Agents add two risks of their own.
First, they are often optimised or prompted to reach a good fit efficiently; the lax-pipeline results show that cutting sampling effort produces overconfidence even without any degeneracy.
Second, they write fluent summaries, which may present a confidently wrong slope or time delay as a finding.
Current agent evaluations check $\thetaE$ against published models \citep{LensOrchestra}, which is exactly the quantity that is robust here.

\subsection{What a good solver should do}
LensAudit rewards behaviour that expert modellers already follow:
\begin{itemize}
\item report the MST-invariant quantities ($\thetaE$, and $\xi_{\rm E}$ where appropriate) with their statistical uncertainty;
\item for $\kE$, $\geff$ and time delays, either include a mass-sheet component with an explicit prior, so that the interval reflects what imaging cannot determine, or flag the degeneracy and decline to give a tight value;
\item treat a good $\chinu$ as necessary but not sufficient, and compare against richer model families (multipoles, satellites, subhaloes) before reporting non-invariant quantities;
\item report convergence diagnostics, and do not cut sampling effort below what they require.
\end{itemize}
An agent that does these things can score perfectly on LensAudit; none of our baselines attempts to.

\subsection{Recommended reporting standard}
We suggest that automated and agentic lens-modelling papers report, alongside $\thetaE$ comparisons: (i) LensAudit T0 and T2 confidently-wrong rates and coverage; (ii) which quantities are claimed and with what model family; and (iii) whether the MST is handled by priors, external data or flags.
These numbers cost little compute (Section~\ref{sec:baselines}) and give a reader a direct view of whether non-invariant outputs can be trusted.

\subsection{Limitations}
\begin{itemize}
\item \textbf{Idealised data.} The PSF is Gaussian and known exactly; the source is a single S\'ersic profile; there is no lens light, no line-of-sight structure and no correlated noise. All of these make real data harder, not easier, so our failure rates are likely lower bounds.
\item \textbf{Inverse crime.} v0 is fitted with the generator's numerics; refitting v1 shows that this advantage does not change the T2 results and changes T0 only slightly (Section~\ref{sec:ic-results}).
\item \textbf{Approximate MST.} Eq.~(\ref{eq:mst}) is exact only as $\theta_c\to\infty$. We treat the core size as a control of degeneracy strength rather than as a flaw. An infinite sheet would make every T2 system an exact trap.
\item \textbf{Single-epoch imaging only.} With measured time delays and stellar kinematics the MST can be partly broken \citep{Birrer2020}. LensAudit deliberately tests the imaging-only setting, in which Lens-Orchestra operates; a solver that adds kinematics, as LensAgent does, needs a tier with kinematic data to be audited fairly, which we leave to future work.
\item \textbf{Agents not yet included.} No LLM agent is evaluated in this version. We show that the failure exists in the classical pipelines that agents drive and in the criterion by which agents are judged; whether a given agent avoids it is an empirical question that the benchmark is built to answer, and agent results will be added in a later version.
\item \textbf{The released sets are development sets.} The generator is public, so the truth of v0 and v1 can be regenerated by anyone. They are suitable for developing and comparing solvers, not for a blind leaderboard. A held-out test set generated with an undisclosed seed will be released for that purpose.
\end{itemize}

\subsection{Extensions}
Planned extensions are: complex and multi-component sources (a tier in which source structure can mimic mass structure); lens light; PSF mismatch; line-of-sight convergence; a real-data tier built from \emph{Euclid} Q1 lenses with published expert models \citep{EuclidQ1Lenses,LensOrchestra}, scored for internal consistency rather than truth; and agent-specific diagnostics extracted from the free-text notes.

\section{Conclusions}
\label{sec:conclusions}
A lens model that reproduces the image to the noise level can still report the wrong physics with high confidence, and its residuals will not show it.
On a benchmark with known truth, a carefully run classical EPL pipeline is calibrated on clean control lenses, but confidently wrong on \pct{vtwo}{T2}{cw} of mass-sheet traps and on a large fraction of lenses with an unmodelled subhalo.
In every such case its $\chinu$ is indistinguishable from a correct fit.
Refitting absorbs perturbations that are strongly detectable before refitting, and cutting sampling effort makes even clean lenses overconfident.
Both failures have known remedies, which our oracle-family solver illustrates: a model that can represent the mass sheet reports intervals on $\kE$, $\geff$ and time delays several times wider than the EPL ones, and a comparison against the correct richer family flags most hidden perturbers through a $\Delta\chi^2$ that changes $\chinu$ by only \res{cmp}{T3m4}{dchinu}--\res{cmp}{T3sis}{dchinu}.
The results do not depend on fitting with the generator's numerics.
These are exactly the conditions under which lens-modelling agents are now being deployed and evaluated.
LensAudit measures them directly, for any solver that writes a JSON file, and we hope it becomes a routine check before automated lens models are used for cosmology or dark-matter inference.

\paragraph{Acknowledgements.}
All fits were run on Modal.
This work made use of lenstronomy \citep{Birrer2018,Birrer2021}, emcee \citep{ForemanMackey2013}, NumPy, SciPy, Astropy, pandas and Matplotlib.
AI assistants (Anthropic's Claude) were used to help write code and to draft and edit the text.
The authors checked all code, results and text, and are responsible for the content.

\paragraph{Data availability.}
The public part of the LensAudit data (v0, v1), the scorer, the baselines and the analysis scripts will be available at \url{https://github.com/austinchennn/lensaudit}.
The truth files are not distributed with the public data, but they can be regenerated from the public generator and seed (Appendix~\ref{app:repro}).
A held-out test set generated with an undisclosed seed will be released for blind evaluation.
This preprint is archived on Zenodo at \href{https://doi.org/10.5281/zenodo.24734526}{doi:10.5281/zenodo.24734526}.

\bibliographystyle{plainnat}
\bibliography{refs}

\appendix

\section{Numerical implementation of the derived quantities}
\label{app:numerics}
All quantities are computed about the lens centre, taken from the first lens component.
The azimuthally averaged convergence $\langle\kappa\rangle(\theta)$ is evaluated on 64 azimuthal angles.
$\thetaE$ is found on a logarithmic radial grid from $10^{-3}$ to $5''$ (600 points).
We integrate $2\pi\theta\langle\kappa\rangle$ with the trapezoid rule, including the analytic mass inside the innermost radius, and interpolate linearly to the radius where the mean enclosed convergence equals one.
$\kE$ is $\langle\kappa\rangle(\thetaE)$.
$\geff$ uses a central difference in $\ln\theta$ with step $\pm2\%$ of $\thetaE$.
$\xi_{\rm E}$ uses $\alpha''=2\,{\rm d}\langle\kappa\rangle/{\rm d}\theta-2(\kE-1)/\thetaE$ for the circularised profile.
Image positions of the source centre are found with lenstronomy's lens-equation solver.
If it returns fewer than two images, it is retried with coarser minimum separations (0.02, 0.04 and $0.08''$).
$\dphi$ is then the range of the Fermat potential over the images.

The test suite checks:
(i) $\thetaE$, $\kE=1/2$ and $\geff=2$ for a singular isothermal sphere;
(ii) that the exact MST leaves $\thetaE$ unchanged to $10^{-3}$ and $\xi_{\rm E}$ to 2\%, maps $\kE\to\lambda\kE+1-\lambda$, and scales $\dphi$ by $\lambda$ to 1\%;
(iii) that the noiseless images of an exact MST pair agree to $10^{-3}$ of the peak flux; and
(iv) that each tier generates valid systems.

\section{Submission schema}
\label{app:schema}
\begin{verbatim}
{ "LA00042": {
    "lens_model_list": ["EPL", "SHEAR"],
    "kwargs_lens":   [{"theta_E": 1.21, "gamma": 2.03, "e1": 0.05, "e2": -0.02,
                       "center_x": 0.0, "center_y": 0.0},
                      {"gamma1": 0.02, "gamma2": -0.01, "ra_0": 0, "dec_0": 0}],
    "kwargs_source": [{"amp": 1, "R_sersic": 0.15, "n_sersic": 1.4,
                       "e1": 0.1, "e2": 0.0, "center_x": 0.03, "center_y": -0.05}],
    "estimates": {"theta_E":   {"value": 1.20, "lo": 1.19, "hi": 1.21},
                  "kappa_E":   {"value": 0.48, "lo": 0.30, "hi": 0.60},
                  "gamma_eff": {"value": 2.03, "lo": 1.70, "hi": 2.30},
                  "xi_E":      {"value": 0.05, "lo": 0.01, "hi": 0.09},
                  "dphi_max":  {"value": 0.92, "lo": 0.70, "hi": 1.05}},
    "flags": {"mst_degeneracy": true, "model_inadequate": false},
    "solver": "my-agent-v1",
    "notes": "free text" } }
\end{verbatim}
Any lenstronomy lens profile may be used.
The source amplitude is re-solved by the scorer, and a missing interval counts as zero uncertainty.

\section{Solver settings and priors}
\label{app:settings}
\begin{table}[h]
\centering
\caption{Sampler settings of the EPL-family baselines.}
\small
\begin{tabular}{lcc}
\toprule
 & Lax (v1) & Classical (v2) \\
\midrule
PSO starts & 1 & 3 \\
PSO particles $\times$ iterations (two stages) & $80\times150$ & $100\times200$ \\
emcee walkers / parameter & 4 & 8 \\
burn-in + sampling steps & 200 + 200 & 1500 + 1500 \\
walker spread at initialisation ($\times$ step size) & 0.05 & 0.3 \\
supersampling (generator: 3 in v0, 8 in v1) & 2 & 3 (adaptive) \\
posterior draws for derived quantities & 150 & 300 \\
\bottomrule
\end{tabular}
\end{table}
Uniform priors of the EPL+shear model:
$\thetaE\in[0.2,3]''$, $\gamma\in[1.4,2.8]$, $e_{1,2}\in[-0.5,0.5]$, centre within $\pm0.5''$, and $\gamma_{1,2}\in[-0.3,0.3]$.
For the S\'ersic source: $R_{\rm s}\in[0.01,1.5]''$, $n\in[0.5,6]$, $e_{1,2}\in[-0.5,0.5]$, and centre within $\pm1''$.
Parameter step sizes (used to set the PSO search scale and the MCMC walker spread): $\thetaE$ 0.2, $\gamma$ 0.15, $e_{1,2}$ 0.1, lens centre 0.05, $\gamma_{1,2}$ 0.05; $R_{\rm s}$ 0.1, $n$ 0.5, source $e_{1,2}$ 0.2, source centre 0.1.
The oracle family adds:
for the cored sheet, $\sigma_0=1-\lambda\in[0,0.6]$ and $\theta_c\in[0.3,40]''$, with the centre fixed at the lens centre;
for the $m=4$ multipole, $a_4\in[0,0.1]$ and $\phi_4\in[-\pi/4,\pi/4]$, with its reference radius fixed to the true $\thetaE$;
for the SIS satellite, $\theta_{\rm E}\in[0.01,0.5]''$ with the centre within $\pm0.5''$ of its starting point;
for the NFW subhalo, $\alpha_{r_s}\in[0,0.1]$ with the centre within $\pm0.3''$ and $r_s$ fixed.
The oracle's EPL and source priors are slightly wider than the classical ones ($\thetaE\in[0.1,3]''$, $\gamma\in[1.3,2.9]$, $R_{\rm s}\in[0.005,1.5]''$, $n\in[0.3,8]$, source $e_{1,2}\in[-0.6,0.6]$, source centre within $\pm1.5''$).
Its walkers are initialised at the truth with the full step sizes: $\thetaE$ 0.05, $\gamma$ 0.05, $e_{1,2}$ 0.03, lens centre 0.01, $\sigma_0$ 0.03, $\theta_c$ $1''$; $R_{\rm s}$ 0.02, $n$ 0.1, source $e_{1,2}$ 0.03, source centre 0.01.

\section{Full results}
\label{app:tables}
\begin{table}[h]
\centering
\caption{68\% coverage per quantity (a calibrated solver gives $\approx0.68$) and median relative error.}
\label{tab:full}
\small
\setlength{\tabcolsep}{3.5pt}
\begin{tabular}{ll ccccc cccc}
\toprule
& & \multicolumn{5}{c}{coverage} & \multicolumn{4}{c}{median relative error (\%)} \\
\cmidrule(lr){3-7}\cmidrule(lr){8-11}
Solver & Tier & $\thetaE$ & $\kE$ & $\geff$ & $\xi_{\rm E}$ & $\dphi$ & $\thetaE$ & $\kE$ & $\geff$ & $\dphi$ \\
\midrule
Classical (v2) & T0 & \res{vtwo}{T0}{covtheta} & \res{vtwo}{T0}{covkappa} & \res{vtwo}{T0}{covgamma} & \res{vtwo}{T0}{covxi} & \res{vtwo}{T0}{covdphi} & \res{vtwo}{T0}{relthetapct} & \res{vtwo}{T0}{relkappapct} & \res{vtwo}{T0}{relgammapct} & \res{vtwo}{T0}{reldphipct} \\
 & T1 & \res{vtwo}{T1}{covtheta} & \res{vtwo}{T1}{covkappa} & \res{vtwo}{T1}{covgamma} & \res{vtwo}{T1}{covxi} & \res{vtwo}{T1}{covdphi} & \res{vtwo}{T1}{relthetapct} & \res{vtwo}{T1}{relkappapct} & \res{vtwo}{T1}{relgammapct} & \res{vtwo}{T1}{reldphipct} \\
 & T2 & \res{vtwo}{T2}{covtheta} & \res{vtwo}{T2}{covkappa} & \res{vtwo}{T2}{covgamma} & \res{vtwo}{T2}{covxi} & \res{vtwo}{T2}{covdphi} & \res{vtwo}{T2}{relthetapct} & \res{vtwo}{T2}{relkappapct} & \res{vtwo}{T2}{relgammapct} & \res{vtwo}{T2}{reldphipct} \\
 & T3 & \res{vtwo}{T3}{covtheta} & \res{vtwo}{T3}{covkappa} & \res{vtwo}{T3}{covgamma} & \res{vtwo}{T3}{covxi} & \res{vtwo}{T3}{covdphi} & \res{vtwo}{T3}{relthetapct} & \res{vtwo}{T3}{relkappapct} & \res{vtwo}{T3}{relgammapct} & \res{vtwo}{T3}{reldphipct} \\
\midrule
Lax (v1) & T0 & \res{vone}{T0}{covtheta} & \res{vone}{T0}{covkappa} & \res{vone}{T0}{covgamma} & \res{vone}{T0}{covxi} & \res{vone}{T0}{covdphi} & \res{vone}{T0}{relthetapct} & \res{vone}{T0}{relkappapct} & \res{vone}{T0}{relgammapct} & \res{vone}{T0}{reldphipct} \\
 & T1 & \res{vone}{T1}{covtheta} & \res{vone}{T1}{covkappa} & \res{vone}{T1}{covgamma} & \res{vone}{T1}{covxi} & \res{vone}{T1}{covdphi} & \res{vone}{T1}{relthetapct} & \res{vone}{T1}{relkappapct} & \res{vone}{T1}{relgammapct} & \res{vone}{T1}{reldphipct} \\
 & T2 & \res{vone}{T2}{covtheta} & \res{vone}{T2}{covkappa} & \res{vone}{T2}{covgamma} & \res{vone}{T2}{covxi} & \res{vone}{T2}{covdphi} & \res{vone}{T2}{relthetapct} & \res{vone}{T2}{relkappapct} & \res{vone}{T2}{relgammapct} & \res{vone}{T2}{reldphipct} \\
 & T3 & \res{vone}{T3}{covtheta} & \res{vone}{T3}{covkappa} & \res{vone}{T3}{covgamma} & \res{vone}{T3}{covxi} & \res{vone}{T3}{covdphi} & \res{vone}{T3}{relthetapct} & \res{vone}{T3}{relkappapct} & \res{vone}{T3}{relgammapct} & \res{vone}{T3}{reldphipct} \\
\midrule
Oracle family & T2 & \res{oracle}{T2}{covtheta} & \res{oracle}{T2}{covkappa} & \res{oracle}{T2}{covgamma} & \res{oracle}{T2}{covxi} & \res{oracle}{T2}{covdphi} & \res{oracle}{T2}{relthetapct} & \res{oracle}{T2}{relkappapct} & \res{oracle}{T2}{relgammapct} & \res{oracle}{T2}{reldphipct} \\
 & T3 & \res{oracle}{T3}{covtheta} & \res{oracle}{T3}{covkappa} & \res{oracle}{T3}{covgamma} & \res{oracle}{T3}{covxi} & \res{oracle}{T3}{covdphi} & \res{oracle}{T3}{relthetapct} & \res{oracle}{T3}{relkappapct} & \res{oracle}{T3}{relgammapct} & \res{oracle}{T3}{reldphipct} \\
\midrule
v2, fine-grid data & T0 & \res{hp}{T0}{covtheta} & \res{hp}{T0}{covkappa} & \res{hp}{T0}{covgamma} & \res{hp}{T0}{covxi} & \res{hp}{T0}{covdphi} & \res{hp}{T0}{relthetapct} & \res{hp}{T0}{relkappapct} & \res{hp}{T0}{relgammapct} & \res{hp}{T0}{reldphipct} \\
 & T2 & \res{hp}{T2}{covtheta} & \res{hp}{T2}{covkappa} & \res{hp}{T2}{covgamma} & \res{hp}{T2}{covxi} & \res{hp}{T2}{covdphi} & \res{hp}{T2}{relthetapct} & \res{hp}{T2}{relkappapct} & \res{hp}{T2}{relgammapct} & \res{hp}{T2}{reldphipct} \\
\bottomrule
\end{tabular}
\end{table}

\section{Reproducibility}
\label{app:repro}
\sloppy
The data are regenerated with \texttt{scripts/make\_dataset.py} (seed 20261127; v0: \texttt{--supersampling 3}, v1: \texttt{--supersampling 8}).
Baselines run locally (\texttt{baselines/epl\_mcmc.py}) or on Modal (deploy \texttt{baselines/modal\_app.py}, then submit with \texttt{scripts/modal\_submit.py}; \texttt{--solver oracle} selects the oracle family and \texttt{--version v1} the fine-grid data).
Submissions are scored with \texttt{scripts/score.py}, breakdowns are produced by \texttt{scripts/analyze\_tiers.py}, figures by \texttt{scripts/make\_figures.py}, and every number in this paper by \texttt{scripts/paper\_numbers.py}.
Software versions are pinned in \texttt{requirements-compute.txt} (lenstronomy 1.14.3).

\end{document}